\documentclass[journal=jacsat,manuscript=article]{achemso}

\usepackage[version=3]{mhchem} 

\author{Kai D. R\"oseler}
\affiliation[Geneva]
{Department of Quantum Matter Physics, University of Geneva, CH-1211 Geneva, Switzerland}
\author{Felix Eder}
\affiliation[Geneva]
{Department of Quantum Matter Physics, University of Geneva, CH-1211 Geneva, Switzerland}
\author{Vladimir Pomjakushin}
\affiliation[PSI]
{Laboratory for Neutron Scattering and Imaging, PSI Center for Neutron and Muon Sciences, Paul Scherrer Institut, CH-5232 Villigen PSI, Switzerland}
\author{Samuel Moody}
\affiliation[PSI]
{Laboratory for Neutron Scattering and Imaging, PSI Center for Neutron and Muon Sciences, Paul Scherrer Institut, CH-5232 Villigen PSI, Switzerland}
\author{Harald O. Jeschke}
\affiliation[Okayama]
{Research Institute for Interdisciplinary Science, Okayama University, Okayama 700-8530, Japan}
\author{Fabian O. von Rohr}
\email{}
\affiliation[Geneva]
{Department of Quantum Matter Physics, University of Geneva, CH-1211 Geneva, Switzerland}
\alsoaffiliation[GQC]
{Geneva Quantum Centre, University of Geneva, CH-1211 Geneva, Switzerland}

\title{A ruby-lattice chromium telluride: \ce{Cr^{2+}} square pyramids and modulated magnetic order in \ce{Cs2Cr6Te7} and \ce{\mathit{A}_4Cr7Te10} ($A$ = Rb, Cs)}

\abbreviations{IR,NMR,UV}

\begin{document}

\begin{tocentry}

\includegraphics{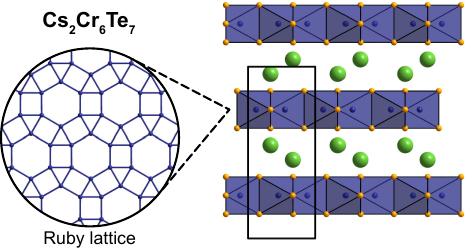}





\end{tocentry}

\begin{abstract}
The ruby lattice, the Archimedean (3.4.6.4) tiling, is among the rarest lattice types realized in crystalline solids. Here we report \ce{Cs2Cr6Te7} (observed composition \ce{Cs_{2+$x$}Cr_{6--4$x$}Te_{7--2$x$}}, $x \approx 0.18$), a layered chromium telluride in which the Cr atoms form a ruby lattice with nearly uniform Cr--Cr distances of 2.72--2.88\,\AA. The lattice is built from edge- and face-sharing \ce{CrTe5} square pyramids, a structural fingerprint of Jahn--Teller-active $d^4$ \ce{Cr^{2+}}. We further show that in the structurally related phases \ce{\mathit{A}_4Cr7Te10} ($A$ = Rb, Cs) the same square-pyramidal units form a ruby lattice fragmented by octahedrally coordinated Cr bridges. All three phases are obtained by lowering the Cr:Te ratio below that of the known \ce{CrTe2}-based alkali chromium tellurides, which leads to new coordination polyhedra, new connectivity, and hence new magnetic lattices. All three phases order magnetically between 113 and 128\,K, with spontaneous moments an order of magnitude below the ordered moment. Neutron diffraction on both \ce{\mathit{A}_4Cr7Te10} phases shows that the ground state is not ferromagnetic but modulated, with the commensurate propagation vector $\mathbf{k}$ = (0, 2/3, 2/3). \ce{Cs2Cr6Te7} is the first chalcogenide and the first \ce{Cr^{2+}} realization of the ruby lattice, and this system offers a chemically defined platform for studying magnetic interactions on this frustrated lattice. Furthermore, we expect the same synthetic approach to provide access to further coordination motifs and magnetic lattices in chalcogen-poor alkali transition-metal chalcogenides.
\end{abstract}


\section{Introduction}

The ground states of solids are set by their crystal structure: which ions occupy which sites, how their coordination polyhedra connect, and which lattice the magnetic ions therefore span. Which lattices are available to experiment is thus a question of crystal chemistry, and each new realization of a simple two-dimensional lattice opens a new model system.\cite{chamorro2021chemistry,canfield2020new,von2023chemical,Nocera_2004_FrustOrg,Cave_2006_Maple}

\begin{figure}[h!]
    \centering
    \includegraphics[width=0.99\textwidth]{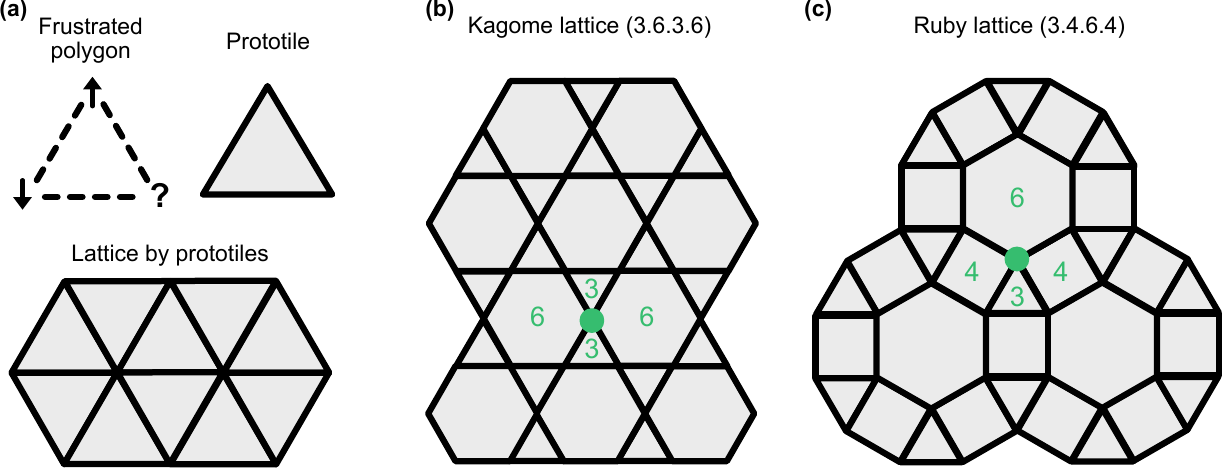}
    \caption{(a) Schematic representation of a frustrated polygon and the creation of a frustrated lattice built from prototiles. (b) Excerpt of a kagome lattice. Green numbers indicate the number of corners of the polygons meeting at a single vertex (green dot), used to determine the vertex configuration. (c) Excerpt of a ruby lattice.}
    \label{fig:Lattice_Intro}
\end{figure}

Magnetic frustration arises when competing magnetic interactions cannot be simultaneously satisfied by any spin configuration.\cite{Ramirez1994_Frustrated} For nearest-neighbor antiferromagnetic exchange, this becomes geometrical frustration, a property of the lattice itself: any network containing odd cycles, triangles in the simplest case, is frustrated.\cite{clark2021quantum,Cave_2006_Maple} Two-dimensional lattices with translational symmetry can be described as tilings of regular polygons. Each polygon acts as a prototile that the symmetry operations of the plane replicate without gaps or overlaps; a single triangle generates the triangular lattice, and combinations of several prototiles generate the remaining tilings. If every vertex is surrounded by the same cyclic sequence of polygons, the tiling is Archimedean. There are exactly eleven Archimedean lattices, each identified by its vertex configuration, such as (3.4.6.4) for a triangle, a square, a hexagon, and a square meeting at every vertex (Figure \ref{fig:Lattice_Intro}).\cite{Gruenbaum1987_Tilings,Richter2004} Most of the eleven are well established in magnetic solids, the (3.6.3.6) kagome lattice being the most prominent example.\cite{Shores_2005_Kagome,Kida2011_Kagome,Jian_2020_Kagome,Freedmann_2010_Kagome} A systematic survey of the inorganic structure databases finds only a few of them to be rare or absent, with the fewest examples for the ruby (3.4.6.4) lattice.\cite{Guo2025_KnownArchi}

The ruby lattice, also known as the bounce lattice,\cite{hu2011topological,jeschke2026realization} is shown in Figure \ref{fig:Lattice_Intro}(c). Every site has four neighbors and belongs to exactly one triangle; the six sites of the unit cell form two triangles, and the network is the medial lattice of the kagome net.\cite{Richter2004} Its bonds fall into two classes, those shared between a triangle and a square ($J_\mathrm{t}$) and those shared between a square and a hexagon ($J_\mathrm{h}$), which are symmetry inequivalent in any crystalline realization. For the classical Heisenberg antiferromagnet with $J_\mathrm{t} = J_\mathrm{h}$, the ground state is a six-sublattice structure with 120$^\circ$ order on each triangle and collinear up--down order around each hexagon;\cite{Richter2004} for $S = 1/2$ the order survives with a strongly reduced sublattice magnetization,\cite{farnell2011spin} and recent tensor-network and resonating-valence-bond studies propose spin-liquid ground states on the same lattice.\cite{jahromi2020topological,maity2024gapped,h4xq-s7wp} Much of this interest was triggered by the realization of the ruby lattice in Rydberg-atom arrays,\cite{Semeghini2021,Verresen2022} and it contrasts with the scarcity of crystalline examples. The three ruby-lattice compounds identified in the database survey, \ce{Al3Ni2Y}, \ce{CsBaCr3F12}, and \ce{BaEu6(Si3B6O24)(OH)2},\cite{Guo2025_KnownArchi} comprise a non-magnetic intermetallic, a fluoride, and a 4$f$ borosilicate; together with the isostructural \ce{CsBaFe3F12}, the two fluorides have recently been argued to be the only genuine ruby-lattice antiferromagnets known to date.\cite{jeschke2026realization} In both phases, the magnetic ion is a trivalent $d^3$ or $d^5$ cation in octahedral fluoride coordination. 

In layered alkali chromium chalcogenides, alkali content and synthesis conditions have emerged as synthetic handles that select between distinct structural motifs.\cite{eder2025_kxcrse2,Roeseler_2026_Q,Roeseler_2026_RbPlaceholder,song2019soft,song2021kinetics} The telluride phases known to date, from the room-temperature ferromagnet 1T-\ce{CrTe2}\cite{Freitas2015,Roeseler2025_CrTe2} and the delafossite-like \ce{\mathit{A}_{1--$x$}CrTe2} phases ($A$ = Li, Na, K, Rb)\cite{Witteveen2023,kobayashi2016,Wang2021,Roeseler_2026_RbPlaceholder,witteveen_2026_KCrTe2_Archix} to the hollandite-like \ce{\mathit{A}Cr5Te8}\cite{Yamazaki2011,Bouteiller2023} and the ladder-like \ce{\mathit{A}_{2.4}Cr8Te14} compounds,\cite{Roeseler_2026_Q} nevertheless share one building principle: \ce{CrTe6} octahedra in edge-sharing \ce{CrTe2} layers, with Cr in oxidation states between +III and +IV, and magnetic lattices that are triangular or derived from the triangular lattice. Divalent chromium, by contrast, is rare in chalcogenides. Cr in binary CrTe is a nominally divalent and results in an itinerant NiAs-type ferromagnet,\cite{ohta1993pressure} and the first alkali chromium sulfide with chromium in the divalent state, \ce{K2Cr3S4}, was reported only recently, with the oxidation state verified by X-ray absorption spectroscopy.\cite{Ghazanfari_2024_K2Cr3S4} Its structure illustrates why \ce{Cr^{2+}} should not be expected in the octahedral layers above: as a consequence of the Jahn--Teller-active $d^4$ configuration, chromium in \ce{K2Cr3S4} adopts square-planar and square-pyramidal sulfur coordination with short Cr--Cr contacts across shared polyhedral faces. Square-pyramidal chromium is also known from oxides such as \ce{Sr2CrO3CrAs}.\cite{Sheath2022_Sr2CrO3CrAs} Lowering the Te:Cr ratio below that of the \ce{CrTe2}-based phases while retaining the alkali metal should therefore not merely dope the known octahedral layers but favor new coordination polyhedra, new connectivity, and hence new magnetic lattices.

Here we report the discovery of \ce{Cs2Cr6Te7}, in which Cr atoms form a ruby lattice, and of the structurally related phases \ce{\mathit{A}_4Cr7Te10} ($A$ = Rb, Cs). All three compounds are built from face-sharing \ce{CrTe5} square pyramids with predominant \ce{Cr^{2+}} character, the telluride analog of the coordination found in \ce{K2Cr3S4}. In \ce{Cs2Cr6Te7}, the pyramids form intact (3.4.6.4) layers; in \ce{\mathit{A}_4Cr7Te10} the same layers are cut into strips by additional, octahedrally coordinated Cr atoms, so that the two structure types are related by insertion of a \ce{CrTe6} per six ruby-lattice sites. While this work was in progress, \ce{Cs4Cr7Te10} was reported by Zhao \textit{et al.}, together with semiconducting transport and a field-insensitive anomaly near 130~K that was tentatively assigned to a density-wave transition.\cite{zhao2026cs} Our magnetization and neutron diffraction data identify this transition as the onset of magnetic order: \ce{Cs2Cr6Te7}, \ce{Cs4Cr7Te10} and \ce{Rb4Cr7Te10} order at $T_\mathrm{C}$ = 114, 113, and 128~K, respectively, with net moments an order of magnitude below the moment per Cr. Neutron powder diffraction on both \ce{\mathit{A}_4Cr7Te10} phases reveals new Bragg reflections at positions not allowed by the nuclear cell, indexed by $\mathbf{k}$ = (0, 2/3, 2/3), i.e.\ a modulated rather than a ferromagnetic ground state, in which the small net moment is the uncompensated remainder. In the following, we describe the two structure types and their relationship, the chemical origin of the square-pyramidal coordination, and the magnetic properties, and we discuss what the intact and the fragmented ruby lattice have in common and where they differ.

\newpage
\section{Experimental}

\subsubsection{Synthesis of \ce{Cs2Cr6Te7} and \ce{Cs4Cr7Te10}}
Single crystals of \ce{Cs2Cr6Te7} were synthesized from the constituent elements in a molar Cs:Cr:Te ratio of 2.18:5.24:6.64. First, a Cs\textsubscript{\textit{x}}Te\textsubscript{\textit{y}} precursor was prepared by carefully adding drops of liquid Cs (\textit{Alfa Aesar}, 99.98\%) to Te powder (ground with an agate mortar from pieces, \textit{Alfa Aesar}, 99.999\%) inside an Ar-filled glovebox, which led to the formation of a mixture of Cs--Te binary compounds. Cr (powder, \textit{Alfa Aesar}, 99.95\%) and the Cs\textsubscript{\textit{x}}Te\textsubscript{\textit{y}} precursor were then placed in an alumina crucible with another crucible on top serving as a lid. The setup was sealed in a quartz ampule under 300\,mbar of Ar. We heated the ampule in a muffle furnace according to the temperature program shown in the Supporting Information (SI), reaching a maximum temperature of 900\,°C, then cooling and reheating multiple times to ensure even element distribution. 
\ce{Cs4Cr7Te10} was obtained analogously using a molar Cs:Cr:Te ratio of 4:7:10. Instead of the temperature program with multiple cooling and reheating cycles, a simple tempering step at 900\,°C (heating and cooling at 30 °Ch\textsuperscript{--1}) can be used as well, albeit resulting in a product not in pure form, as indicated by additional reflections in PXRD and inhomogeneities in SEM-EDS.

\subsubsection{Synthesis of \ce{Rb4Cr7Te10}}
\ce{Rb4Cr7Te10} was synthesized analogously to \ce{Cs4Cr7Te10} except instead of a  Cs--Te precursor, a Rb--Te precursor was used. Rb and Te in a molar ratio of 4:10 were placed in an alumina crucible, which was closed by placing another crucible on top. This set was sealed under 300\,mbar of Ar in a quartz ampule. The ampule was heated at 50\,°Ch\textsuperscript{--1} to 500\,°C which was held for 24\,h, and then cooled at 50\,°Ch\textsuperscript{--1} to room temperature. The obtained Rb--Te precursor was then used analogously to the  Cs--Te precursor in the synthesis of \ce{Cs4Cr7Te10}.

\subsubsection{Sample handling}
All sample preparations, including mixing of starting materials, opening of ampules, sample grinding, and filling of PXRD capillaries, were conducted in an Ar-filled glovebox to avoid possible reactions with air and moisture. Single crystals for single-crystal diffraction experiments were selected from samples submerged under perfluorinated oil.

\subsubsection{Powder X-ray diffraction (PXRD)}
Capillary PXRD data were collected on a \textit{Bruker} D8 Discover diffractometer equipped with a LynxeyeXE detector using Mo-K\textsubscript{$\alpha$} radiation ($\lambda$\,=\,0.71073\,\AA) in a 2$\theta$ scan in the range of 2.5--49°. The beam was shaped by a 6\,mm focusing Göbel mirror and size-selected by a 0.6\,mm slit. Rietveld refinements of the intensity data were performed using the TOPAS-Academic software. For \ce{Cs2Cr6Te7} a recursive stacking-disorder model was created based on geometrically conceivable layer translations, and the stacking probabilities were determined by the minimum of \textit{R}\textsubscript{wp}. \cite{Topas,Dinnebier_2019_Topas}

\subsubsection{Single crystal X-ray diffraction (SXRD)} 
Single-crystal X-ray diffraction (SXRD) experiments were performed under a stream of cooled \ce{N2} at 100\,K on an Oxford Diffraction Supernova diffractometer using Mo K\textsubscript{$\alpha$} radiation ($\lambda$\,=\,0.71073\,\AA). Pre-experiment screenings, data collection, data reduction, and absorption correction were performed using the program suite CrysAlisPro.\cite{Rigaku2015} The crystal structure was solved with the dual space method in SHELXT.\cite{Sheldrick2015XT} Least squares refinements of F\textsuperscript{2} were performed using SHELXL\cite{Sheldrick2015XL}.

\subsubsection{DFT calculations} 
Electronic structure calculations were performed with the all-electron full-potential local-orbital code FPLO\cite{koepernik1999full} in combination with the generalized gradient approximation (GGA) exchange and correlation functional.\cite{perdew1996generalized} Strong correlations on the Cr $3d$ orbitals were accounted for by a GGA+$U$ functional\cite{liechtenstein1995density} for several values of $U$ with $J_\mathrm{H}$ = 0.72\,eV fixed following reference~\citenum{mizokawa1996electronic}. The calculations are based on the single-crystal structures determined at 100\,K; for \ce{Cs2Cr6Te7} the defect-free parent structure with fully occupied Cr and Te sites and without the in-layer Cs site was used. The size of the Cr moments was determined by fixed-spin-moment calculations, in which the total moment per unit cell is constrained and the energy is minimized as a function of this constraint. Exchange couplings were estimated by energy mapping\cite{jeschke2015barlowite,jeschke2019kagome} onto the Heisenberg Hamiltonian $H = \sum_{i<j} J_{ij}\,\mathbf{S}_i \cdot \mathbf{S}_j$, restricted to the spin configurations that could be converged.

\subsubsection{Magnetization experiments} 
Field- and temperature-dependent magnetization measurements were performed in a Physical Property Measurement System in a cryogen-free system (PPMS DynaCool) from \textit{Quantum Design} equipped with the vibrating sample magnetometer (VSM) option. \textit{m}(\textit{T}) data were recorded in the temperature range of 1.8--300\,K with a sweep rate of 5\,K/min at applied magnetic fields of 0.01\,T, 1\,T, and 5\,T. For \textit{m}($H$), an interval of --9 T to 9\,T was scanned at 50\,G/s at temperatures of 1.8\,K, 110\,K, 150\,K, and 300\,K. ZFC measurements were conducted after removing an applied magnetic field of 1\,T using field oscillations at 300\,K, followed by cooling down to $T = 1.8$\,K, at which the field of 0.01\,T was applied. 

\subsubsection{Neutron powder diffraction}
Neutron powder diffraction experiments were performed on the DMC Cold Neutron Diffractometer and HRPT High-Resolution Powder Diffractometer for Thermal Neutrons at the Swiss Spallation Neutron Source at the Paul Scherrer Institute in Villigen, Switzerland. Inside a helium-filled glovebox, finely ground powders of \ce{Rb4Cr7Te10} and \ce{Cs4Cr7Te10} were sealed in aluminum or vanadium sample containers with an inner diameter of 7.5\,mm, using indium wire. Diffraction data at DMC were collected at $T=2$\,K and $T=150$\,K with a neutron wavelength of 3.815\,\AA, and at HRPT with a neutron wavelength of 2.445\,\AA\,at $T=1.5$\,K and $T=150$\,K. Rietveld refinements were performed using the FullProf Suite, and the magnetic symmetries were analyzed with the k-search program in FullProf and with ISODISTORT in ISOTROPY.\cite{Isodistort,Isodisplace}

\newpage
\section{Results and Discussion}

\subsection{Synthesis}

If a lower tellurium content drives chromium towards the divalent state and away from octahedral coordination, the compositions of interest lie beyond the known alkali chromium tellurides, i.e.\ at chromium-tellurium ratios below the $\sim$1:2 of the delafossite-like \ce{\mathit{A}_{1-$x$}CrTe2} phases.\cite{Witteveen2023,kobayashi2016,Wang2021,Roeseler_2026_RbPlaceholder} We therefore explored the Te-poor region of the Cs--Cr--Te system by solid-state reactions of the elements, using a pre-reacted Cs--Te precursor to handle the alkali metal. Two new phases form in this region, both as black, plate-shaped crystals: \ce{Cs2Cr6Te7} (observed composition \ce{Cs_{2+$x$}Cr_{6--4$x$}Te_{7--2$x$}}, $x \approx 0.18$) and \ce{Cs4Cr7Te10}, with formal chromium valences of +2.1 and +2.3. Both can be prepared directly from stoichiometric mixtures; the heavier-alkali delafossite-like \ce{Cs_{1--$x$}CrTe2}, by contrast, was so far not observed. We find that the same synthetic route gives the Rb analog \ce{Rb4Cr7Te10} also as black crystals. In our attempts, the ruby-lattice phase could not be obtained with Rb: reactions aimed at \ce{Rb2Cr6Te7} yielded no crystals suitable for structure determination.

\subsection{Crystal structure of \ce{Cs2Cr6Te7}: the ruby-lattice phase}

\begin{figure}[h!]
    \centering
    \includegraphics[width=0.99\textwidth]{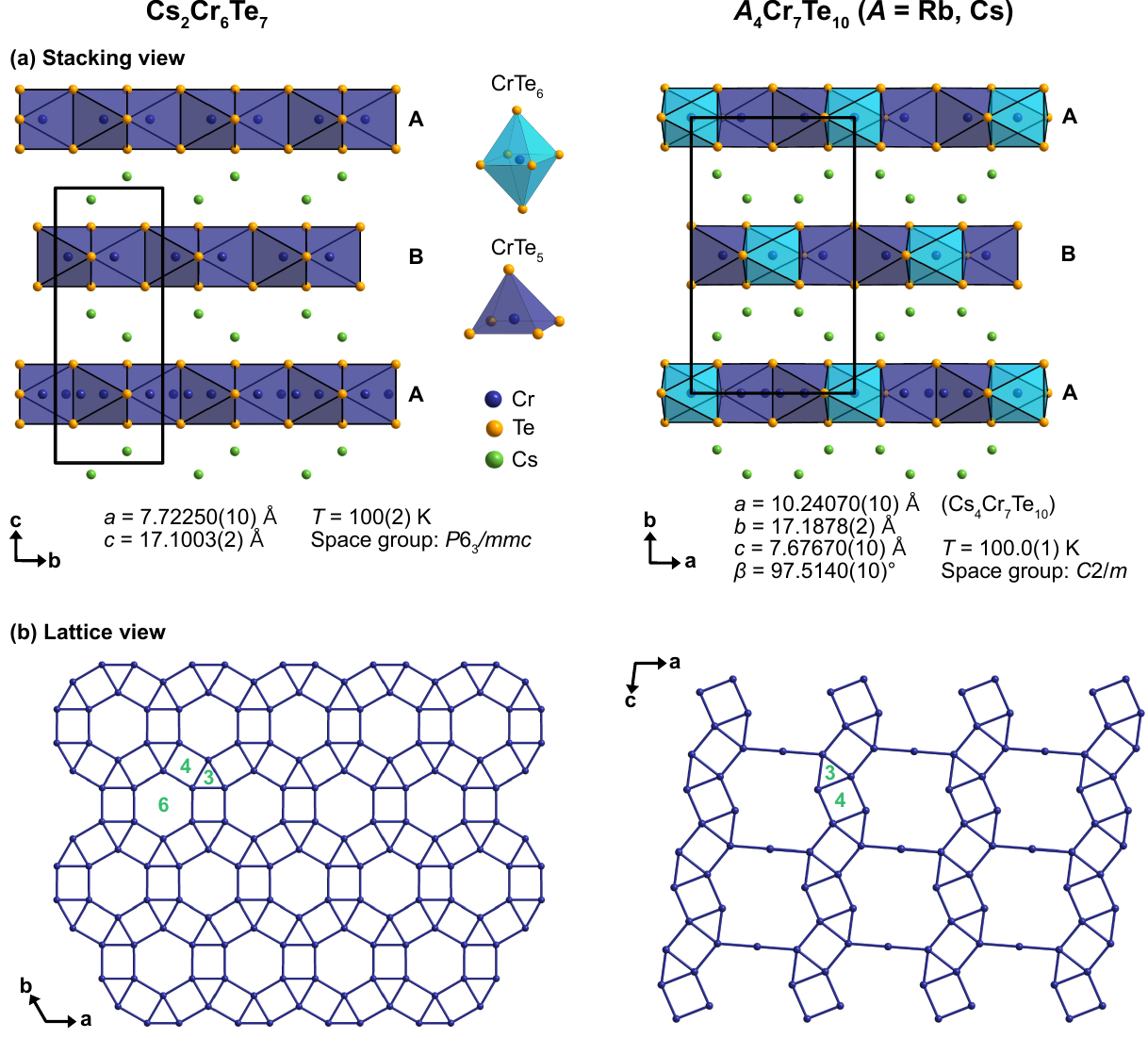}
    \caption{(a) Stacking view of the crystal structures of \ce{Cs2Cr6Te7} (observed composition \ce{Cs_{2+$x$}Cr_{6--4$x$}Te_{7--2$x$}}, $x \approx 0.18$) viewed along \textbf{a} and of \ce{Cs4Cr7Te10} viewed along \textbf{c}. Atoms are drawn as blue (Cr), orange (Te), and green (Cs) spheres of arbitrary radius. \ce{CrTe5} square pyramids are depicted in dark blue and \ce{CrTe6} octahedra in light blue. The letters A and B indicate the stacking sequence. Black lines represent the unit cells edges. (b) Cr--Cr connectivity of the two layer types: the intact (3.4.6.4) ruby lattice of \ce{Cs2Cr6Te7} and the fragmented ruby lattice of \ce{\mathit{A}_4Cr7Te10}.}
    \label{fig:structure}
\end{figure}

\ce{Cs2Cr6Te7} crystallizes in the hexagonal space group $P6_3/mmc$ with $a$\,=\,7.72250(10)\,\AA,\linebreak $c$\,=\,17.1003(2)\,\AA\ and $V$\,=\,883.18(3)\,\AA$^3$ at 100\,K. Details of data collection and refinement are given in Table~\ref{tbl:crydata_Bounce}, and atomic positions are given in Table~\ref{tbl:positions}. The crystal structure consists of \ce{Cr6Te7} layers parallel to (001) in an ABAB stacking sequence, separated by layers of Cs cations (Figure~\ref{fig:structure}(a)).

The building unit of the layers is a \ce{Cr6Te13} cluster of six face-sharing \ce{CrTe5} square pyramids whose common apex is a single Te atom (Te1) located within the Cr plane. These units are connected by edge sharing into the \ce{Cr6Te7} layer; the layer contains no \ce{CrTe6} octahedra. The resulting Cr--Cr network is the (3.4.6.4) ruby lattice: every Cr atom has four Cr neighbors and belongs to exactly one triangle, and the Cr--Cr bonds enclose triangles, squares, and hexagons in the sequence (3.4.6.4) around every vertex. The lattice contains two crystallographically independent Cr sites (Cr1 and Cr2, both on Wyckoff position 6$h$), each of which forms one of the two triangles of the unit cell, while the hexagons are built from alternating Cr1 and Cr2 atoms around the central Te1. The Cr--Cr distances within the triangles are $\approx$2.72\,\AA\ (Cr2) and $\approx$ 2.75\,\AA\ (Cr1), while the distances along the hexagon edges, which coincide with the second pair of square edges, are $\approx$ 2.88\,\AA. 

The two symmetry-inequivalent bond classes of the ruby lattice, $J_\mathrm{t}$ and $J_\mathrm{h}$, thus correspond to Cr--Cr distances that differ by only about 6\,\%. In this respect, \ce{Cs2Cr6Te7} is close to the Archimedean ideal of a single bond length, considerably closer
than the ruby lattice of the Rydberg-array experiments, in which the two distances differ by a factor of $\sqrt{3}$.\cite{Semeghini2021} Strictly speaking, the lattice is Archimedean in its topology but not in its symmetry, since the two Cr sites are not related by a symmetry operation of the crystal.

The Te atoms define the exchange paths between these Cr atoms (Table~\ref{tbl:pathsK_round}). All nearest-neighbor bonds are bridged by Te at Cr--Te--Cr angles of only 60$^\circ$: the triangle edges by two Te2 atoms across a shared polyhedral edge, and the hexagon edges by Te1 and two Te2 atoms across a shared face; at these angles and at Cr--Cr distances below 2.9\,\AA, the Cr $d$ orbitals overlap directly. Two further paths lie beyond the nearest neighbors. Across each square, the diagonal pair of Cr atoms at 3.97\,\AA\ is linked by two Te2 atoms at an angle of 94$^\circ$ ($J_\mathrm{d}$, two per Cr), and across each hexagon, the central Te1 atom links the two opposite Cr atoms at 5.76\,\AA\ through a linear 180$^\circ$ path ($J_{180}$, one per Cr). The ruby lattice of \ce{Cs2Cr6Te7} thus offers four distinct exchange paths. Their magnetic consequences are discussed below.

The \ce{Cr6Te7} layers are not free of defects. A second Cs site (Cs2, 6$h$) lies within the Cr plane and is occupied to 6.1(2)\,\%; its occupation is coupled to a deficiency of 12.7\,\% on both Cr sites and of 6.1\,\% on Te2. The best structural model that accounts for this is the replacement of a \ce{Cr4Te2} unit, i.e.\ two edge-sharing pairs of pyramids, by one Cs atom, which leads to the sum formula \ce{Cs_{2+$x$}Cr_{6--4$x$}Te_{7--2$x$}} with $x$\,=\,0.18 based on the structural refinement. The defects are therefore not isolated Cr vacancies but correlated \ce{Cr4Te2} voids filled by Cs, and the refined composition \ce{Cs_{2.18}Cr_{5.28}Te_{6.64}} agrees with EDS (\ce{Cs_{2.18(7)}Cr_{5.20(11)}Te_{6.44(7)}}, see Supporting Information (SI)). Throughout this work, we refer to the phase by the composition of its defect-free parent, \ce{Cs2Cr6Te7}, in which all Cr atoms are divalent. The observed composition corresponds to a formal chromium valence of $(12-5x)/(6-4x)$\,=\,$+2.10$, i.e.\ the \ce{Cr4Te2}-for-Cs substitution does not move the Cr valence from the divalent regime. We note that defects of this kind are common in geometrically frustrated magnets and need to be taken into account when interpreting their magnetic properties.\cite{chamorro2021chemistry,norman2016colloquium,paul2025toward}

The powder diffraction analysis of \ce{Cs2Cr6Te7} proved more challenging than for the single crystals. While a Pawley refinement was satisfactory, a Rietveld refinement with the single-crystal model showed significant, reflection-dependent intensity mismatches and broadening. We consider stacking errors to be the cause of this. The \ce{Cr6Te7} layer has layer symmetry $P(6/m)mm$, and the two theoretically possible symmetry-equivalent positions of the adjacent layer, related by translations of $\pm\dfrac{a}{3}\mp\dfrac{b}{3}$, make the structure a candidate for stacking disorder. An OD analysis\cite{Dornberger_1956_OD}, given in the SI, yields two maximum-degree-of-order polytypes, the hexagonal ABAB sequence ($P6_3/mmc$) found by SXRD and a rhombohedral ABCABC sequence ($R\bar{3}m$). A stacking-disorder model implemented in TOPAS substantially reduces the intensity mismatches, with the best agreement for a stacking-disorder model of both stacking types (SI). Reconstructed reciprocal-lattice planes from the SXRD data, however, show almost no diffuse scattering along $c^*$ (SI), indicating that the stacking disorder is either introduced by grinding, varies strongly between crystals, or that strain and a partial ordering of the in-layer Cs atoms contribute to the powder line shapes. In either case, the average layer structure, and with it the ruby lattice, is unaffected.

\begin{figure}[h!]
    \centering
    \includegraphics[width=0.8\textwidth]{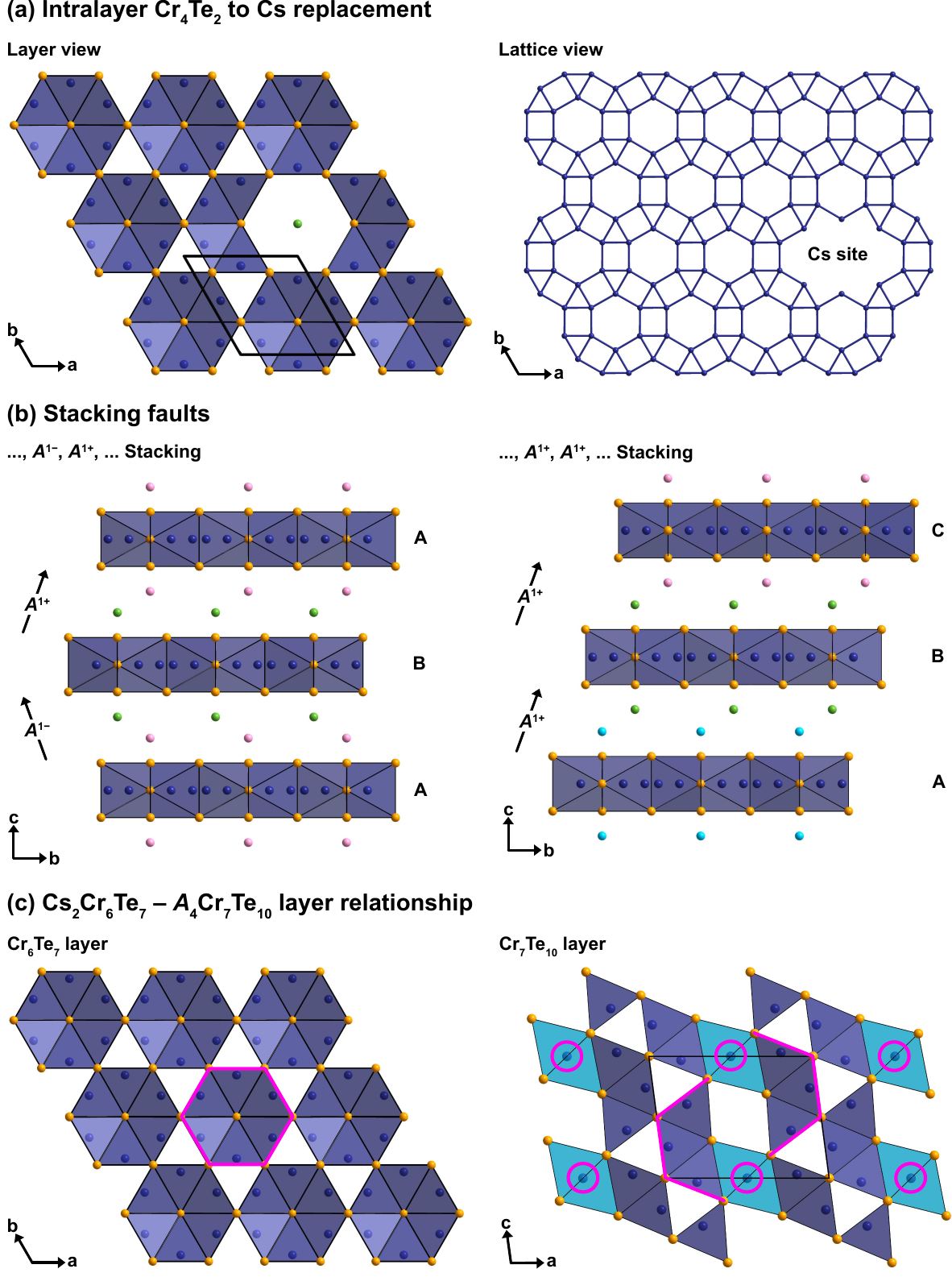}
    \caption{(a,b) Overview of models of structural disorder in \ce{Cs2Cr6Te7}. (a) Statistical intralayer replacement of \ce{Cr4Te2} by Cs in a layer view and lattice view. (b) Stacking faults created by two different stacking possibilities: AB stacking and ABC stacking. (c) Structural relationship between a \ce{Cr6Te7} layer and a \ce{Cr7Te10} layer. Pink color visualizes the splitting of \ce{Cr6Te13} units into \ce{Cr3Te9} halves and the insertion of \ce{CrTe6} octahedra.}
    \label{fig:faults}
\end{figure}

\subsection{Crystal structure of \ce{\mathit{A}_4Cr7Te10} ($A$ = Rb, Cs): the fragmented ruby lattice}

\ce{Cs4Cr7Te10} and \ce{Rb4Cr7Te10} are isostructural and crystallize in a unique structure type in space group $C2/m$, with $a$\,=\,10.24070(10)\,\AA, $b$\,=\,17.1878(2)\,\AA, $c$\,=\,7.67670(10)\,\AA,\linebreak $\beta$\,=\,97.5140(10)$^\circ$, $V$\,=\,1339.61(3)\,\AA$^3$ for \ce{Cs4Cr7Te10} and $a$\,=\,10.2711(2)\,\AA, $b$\,=\,16.4048(3)\,\AA, $c$\,=\,7.6946(2)\,\AA, $\beta$\,=\,97.781(2)$^\circ$, $V$\,=\,1284.57(5)\,\AA$^3$ for \ce{Rb4Cr7Te10}, both at 100\,K (Tables~\ref{tbl:crydata_Bounce} and \ref{tbl:positions}). The structure of \ce{Cs4Cr7Te10} agrees with that reported by Zhao \textit{et al.}\cite{zhao2026cs} in space group, atomic arrangement, and, within thermal expansion between 100 and 300\,K, lattice parameters. The structures are built from \ce{Cr7Te10} layers parallel to (010) in an ABAB stacking sequence, intercalated by the alkali cations, situated at a single, fully occupied site in the interlayer space (Figure~\ref{fig:structure}(a)). The smaller Rb cation reduces the interlayer spacing ($b/2$) by 0.39\,\AA\, relative to the Cs compound while leaving the in-plane metrics almost unchanged.

The \ce{Cr7Te10} layer is best understood as a derivative of the \ce{Cr6Te7} layer, as discussed above for \ce{Cs2Cr6Te7} (Figure~\ref{fig:faults}(b,c)). Six of the seven Cr atoms per formula unit (Cr1, Cr2, Cr3; 4$i$) retain the square-pyramidal \ce{CrTe5} coordination and form \ce{Cr3Te9} units of three face-sharing pyramids with a common apical Te atom, i.e. essentially one half of a \ce{Cr6Te13} unit. The seventh Cr atom (Cr4; 2$a$) is coordinated by six Te atoms in a uniaxially distorted octahedron. Each \ce{CrTe6} octahedron shares faces with two \ce{Cr3Te9} units, forming an S-shaped group of six pyramids and one octahedron. Hence, the \ce{Cr7Te10} layer can be realized from the \ce{Cr6Te7} layer by inserting one additional Cr in an octahedral coordination per six ruby-lattice sites and thereby shearing the layer to accommodate it.

The consequences for the Cr--Cr network are shown in Figure~\ref{fig:structure}(b). The triangles and squares of the ruby lattice are preserved and form zig-zag chains of a (3.4) tiling along \textbf{c}, but the hexagons are broken: neighboring chains are connected only through the octahedral Cr atoms, which carry two Cr--Cr contacts to each adjacent chain. We refer to this network as a fragmented ruby lattice. In contrast to the Archimedean lattices, its tiling connectivity is one-dimensional rather than two-dimensional, and the inserted Cr atoms sit on sites of a different coordination.

With charges of +1 and --2 for the alkali cations and Te, the sum formula gives an average chromium valence of 16/7\,$\approx$\,+2.29, which, with integer valences on the four Cr sites, would correspond to 5$\times$Cr\textsuperscript{2+} + 2$\times$Cr\textsuperscript{3+} or 6$\times$Cr\textsuperscript{2+} + 1$\times$Cr\textsuperscript{4+}. Such a potential distinct charge separation cannot be confirmed on the basis of the distribution of interatomic Cr--Te distances. Calculation of bond valence sums\cite{brownBVS,BreseOKeeffe} do not lead to a discrimination between the four Cr sites with values of 2.5--3.0 valence units. These increased values are no reason for concern, as the available Cr--Te bond parameters are not specific to the oxidation state. In general, the Cr--Te bond lengths in the \ce{CrTe5} square pyramids are all in the 2.70--2.75 \AA range and, by this, create a slightly smaller coordination environment than in the \ce{CrTe5} pyramids of \ce{Cs2Cr6Te7}. This would be in line with the larger average oxidation number of the Cr atoms. We will therefore in the following describe the chromium atoms in \ce{\mathit{A}_4Cr7Te10} as predominantly divalent with some admixture of higher valence.

\subsection{Square-pyramidal \ce{Cr^{2+}} in both structure types}

The common feature of both layer types is the \ce{CrTe5} square pyramid, and it has a close precedent. In \ce{K2Cr3S4}, the first alkali chromium sulfide with chromium in the divalent state, in contrast to the \ce{Cr^{3+}} phases \ce{\mathit{A}CrS2}, chromium adopts square-planar and square-pyramidal sulfur coordination in face-sharing arrangements with short Cr--Cr contacts; the divalent state was confirmed by X-ray absorption spectroscopy.\cite{Ghazanfari_2024_K2Cr3S4} The chemistry of the present compounds closely matches this precedent, with an alkali chalcogenide host, chromium in a divalent state, face-sharing polyhedra, and Cr--Cr distances below 2.9\,\AA. Together, the two observations establish the square pyramid as a recurring motif of \ce{Cr^{2+}} in chalcogenides. The reason is the electronic configuration: Cr\textsuperscript{2+} has a high-spin $d^4$ configuration with a degenerate $e_g$ level and is therefore Jahn--Teller-active. In most Cr\textsuperscript{2+} compounds, this manifests as an elongated octahedron; the square pyramid, with one apical ligand removed entirely, is the extreme form of this distortion. The dense packing of face-sharing pyramids brings the Cr atoms to distances of 2.72 to 2.90\,\AA, within the range of direct metal--metal interactions, which may further stabilize the square-pyramidal coordination. Outside this family the motif is rare; the only other examples are \ce{CrO5} pyramids of Cr\textsuperscript{3+} in oxides such as \ce{Sr2CrO3CrAs}.\cite{Sheath2022_Sr2CrO3CrAs}

\begin{table}
  \caption{Crystallographic data for single-crystals of \ce{Cs2Cr6Te7}, \ce{Cs4Cr7Te10}, and \ce{Rb4Cr7Te10}.}
  \label{tbl:crydata_Bounce}
  \small
  \begin{tabular}{lllll}
\multicolumn{4}{l}{\textbf{Physical, crystallographic, and analytical data}}\\
\hline
 & \textbf{\ce{Cs2Cr6Te7}} & \textbf{\ce{Cs4Cr7Te10}} & \textbf{\ce{Rb4Cr7Te10}}\\
Chemical formula & \ce{Cs_{2.18}Cr_{5.24}Te_{6.64}} & \ce{Cs4Cr7Te10} & \ce{Rb4Cr7Te10} \\
CCDC Deposition code & 2601799 & 2601800 & 2601798\\
Mol. wt. (g $\cdot$ mol$^{-1}$) & 1409.16 & 2171.64 & 1981.88 \\
Crystal system & hexagonal & monoclinic & monoclinic\\
Space group & $P6_{3}/mmc$ (194) & $C2/m$ (12) & $C2/m$ (12) \\
$a$ (\AA) & 7.72250(10) & 10.24070(10) & 10.2711(2) \\
$b$ (\AA) & -- & 17.1878(2) & 16.4048(3) \\
$c$ (\AA) & 17.1003(2) & 7.67670(10) & 7.6946(2) \\
$\beta$ (°) & -- & 97.5140(10) & 97.781(2) \\
$V$ (\AA$^{3}$) & 883.18(3) & 1339.61(3) & 1284.57(5) \\
$Z$ & 2 & 2 & 2\\
Calculated density (g $\cdot$  cm$^{-3}$) & 5.299 & 5.384 & 5.124 \\
Temperature (K) & 100(2) & 100.0(1) & 100.0(1)\\
Diffractometer & \multicolumn{3}{c}{Oxford Diffraction Supernova} \\
Radiation ($\lambda$) & \multicolumn{3}{c}{Mo K$\alpha$ (0.71073 \AA)} \\
Crystal color & metallic black & metallic black & metallic black\\
Crystal description & plate & plate & plate\\
Crystal size (mm$^{3}$) & 0.24 $\times$ 0.16 $\times$ 0.05 & 0.18 $\times$ 0.10 $\times$ 0.04 & 0.07 $\times$ 0.05 $\times$ 0.05 \\
Linear absorption coefficient (mm$^{-1}$) & 18.257 & 18.749 & 21.495 \\
Scan mode & \multicolumn{3}{c}{$\omega$}\\
Recording range $\theta$ (°) & 3.046 to 30.550 & 2.670 to 34.9160 & 2.355 to 32.943 \\
$h$ range & --11 $\le h \le$ +10 & --16 $\le h \le$ +16 & --15 $\le h \le$ +15 \\
$k$ range & --11 $\le k \le$ +11 & --27 $\le k \le$ +27 & --24 $\le h \le$ +24  \\
$l$ range & --24 $\le l \le$ +24 & --12 $\le l \le$ +12 & --11 $\le h \le$ +11  \\
No. of measured reflections & 37048 & 53971 & 41465 \\
[1ex]\\
\multicolumn{4}{l}{\textbf{Data reduction}} \\
Completeness (\%) & 99.7 & 99.9 & 100 \\
No. of independent reflections & 564 & 2999 & 2427\\
$R_{\rm int}$ (\%) & 4.12 & 8.49 & 6.68 \\
$R_{\mathrm{\sigma}}$ (\%) & 0.68 & 3.04 & 2.66 \\
Absorption correction & faces & spherical & faces \\
Independent reflections \\ with I $\geq$ 2.0$\sigma$ & 507 & 2540 & 2116 \\
[1ex]\\
\multicolumn{4}{l}{\textbf{Refinement}}\\
$R1$ (obs / all) (\%) & 2.28 / 2.62 & 3.23 / 4.37 & 2.63 / 3.38 \\
$wR2$ (obs / all) (\%) & 6.09 / 6.36 & 7.56 / 8.33 & 5.48 / 5.75 \\
$GOF$ & 1.496 & 1.097 & 1.042 \\
No. of refined parameters & 26 & 57 & 57 \\
No. of restraints & 0 & 0 & 0\\
Difference Fourier residues ($e^-$\AA$^{-3}$) & --0.969, +1.030 & --1.849, +3.180 & --1.591, +2.045 \\
    \hline
  \end{tabular}
\end{table}

\begin{table}
  \caption{Crystallographic sites in \ce{Cs4Cr7Te10}, \ce{Rb4Cr7Te10} and \ce{Cs_{2+\textit{x}}Cr_{6-4\textit{x}}Te_{7--2\textit{x}}} ($x \approx 0.18$) including site occupation factor (S.O.F.) and Wyckoff position.}
  \label{tbl:positions}
  \small
  \begin{tabular}{llllll}
    \hline
    \hline
    \multicolumn{6}{l}{\textbf{\ce{Cs_{2+\textit{x}}Cr_{6-\textit{x}}Te_{7--2\textit{x}}}}}\\
    \hline
    Site  & Wyckoff & S.O.F. & \textit{x} & \textit{y} & \textit{z} \\
    \hline
    Te1 & 2\textit{c} & 1 & 2/3 & 1/3 & 3/4\\
    Te2 & 12\textit{k} & 0.939(2) & 0.16566(3) & 0.83434(3) & 0.85843(2)\\
    Cs1 & 4\textit{f} & 1 & 2/3 & 1/3 & 0.54211(5)\\
    Cs2 & 6\textit{h} & 0.061(2) & 0.1646(7) & 0.8354(7) & 3/4\\
    Cr1 & 6h & 0.873(6) & 0.88117(12) & 0.7623(2) & 3/4\\
    Cr2 & 6h & 0.873(6) & 0.0985(2) & 0.54926(12) & 3/4\\
    \hline
    \hline
    \multicolumn{6}{l}{\textbf{\ce{Cs4Cr7Te10}}}\\
    \hline 
    Site  & Wyckoff & S.O.F. & \textit{x} & \textit{y} & \textit{z} \\
    \hline \hline
    Te1 & 8\textit{j} & 1 & 0.16134(3) & 0.10588(2) & 0.18712(4)\\ 
    Te2 & 4\textit{i} & 1 & 0.18461(4) & 0 & 0.69191(6)\\
    Te3 & 4\textit{h} & 1 & 0 & 0.39252(2) & 1/2\\
    Te4 & 4\textit{g} & 1 & 0 & 0.39289(2) & 0\\
    Cs1 & 8\textit{j} & 1 & 0.34237(3) & 0.29446(2) & 0.26139(5)\\ 
    Cr1 & 4\textit{i} & 1 & 0.30602(10) & 0 & 0.39229(14)\\
    Cr2 & 4\textit{i} & 1 & 0.30661(10) & 0 & 0.03165(14)\\
    Cr3 & 4\textit{i} & 1 & 0.54566(10) & 0 & 0.25874(14)\\
    Cr4 & 2\textit{a} & 1 & 0 & 0 & 0\\  
    \hline
    \hline
    \multicolumn{6}{l}{\textbf{\ce{Rb4Cr7Te10}}}\\
    \hline 
    Site  & Wyckoff & S.O.F. & \textit{x} & \textit{y} & \textit{z} \\
    \hline
    Te1 & 8\textit{j} & 1 & 0.16215(2) & 0.11084(2) & 0.18582(3)\\ 
    Te2 & 4\textit{i} & 1 & 0.18485(4) & 0 & 0.68948(5) \\
    Te3 & 4\textit{h} & 1 & 0 & 0.38773(2) & 1/2 \\
    Te4 & 4\textit{g} & 1 & 0 & 0.38823(2) & 0 \\
    Rb1 & 8\textit{j} & 1 & 0.35146(4) & 0.29332(3) & 0.25116(6) \\ 
    Cr1 & 4\textit{i} & 1 & 0.30649(9) & 0 & 0.03030(12) \\
    Cr2 & 4\textit{i} & 1 & 0.30644(8) & 0 & 0.39118(12) \\
    Cr3 & 4\textit{i} & 1 & 0.54578(9) & 0 & 0.25861(12) \\
    Cr4 & 2\textit{a} & 1 & 0 & 0 & 0 \\
    \hline \hline
  \end{tabular}
\end{table}

\newpage
\subsection{Magnetic properties}

\begin{figure}[h!]
    \centering
    \includegraphics[width=0.99\textwidth]{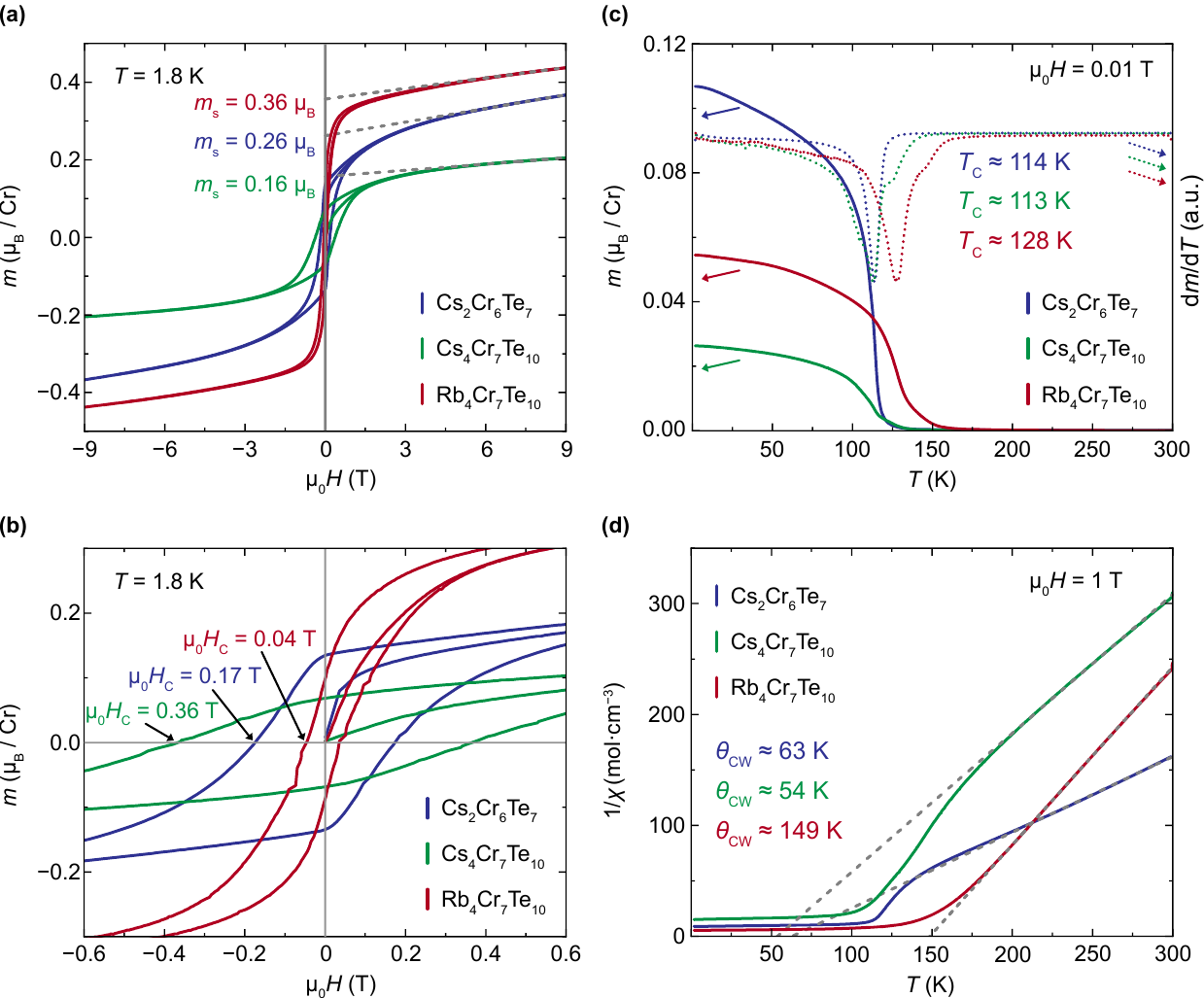}
    \caption{Magnetization of \ce{Cs2Cr6Te7}, \ce{Cs4Cr7Te10} and \ce{Rb4Cr7Te10}, normalized per Cr atom. (a) Isothermal magnetization at 1.8\,K between $-9$ and 9\,T. Dashed lines are linear fits to the 6--9\,T data; their intercepts at $H$ = 0 define the spontaneous moments $m_\mathrm{s}$. (b) Low-field region of the same loops, with the coercive fields $H_\mathrm{c}$. (c) Field-cooled magnetization at 0.01\,T (solid) and its temperature derivative (dotted, right axis); $T_\mathrm{C}$ is taken as the minimum of d$m$/d$T$. Zero-field-cooled data are shown in the SI. (d) Inverse molar susceptibility at 1\,T. Dashed lines are Curie--Weiss fits between 200 and 300\,K, extended to the temperature axis.}
    \label{fig:Bounce_Magnetism}
\end{figure}

Magnetization measurements were performed on polycrystalline samples. All moments are given per Cr atom, using the refined compositions (Figure~\ref{fig:Bounce_Magnetism}, Table~\ref{tbl:magnetism}). All three compounds show a sharp rise of the low-field magnetization at $T_\mathrm{C}$ = 114\,K for \ce{Cs2Cr6Te7}, 113\,K for \ce{Cs4Cr7Te10} and 128\,K for \ce{Rb4Cr7Te10}, defined by the minimum
of d$m$/d$T$ at 0.01\,T (Figure~\ref{fig:Bounce_Magnetism}(c)). Zero-field-cooled and field-cooled curves separate at $T_\mathrm{C}$; the zero-field-cooled magnetization levels off below the transition without a cusp (SI).

\begin{table}
  \caption{Magnetic parameters of \ce{Cs2Cr6Te7} and \ce{\textit{A}4Cr7Te10} (\textit{A} = Rb, Cs) from magnetization measurements}
  \label{tbl:magnetism}
  \small
  \resizebox{\textwidth}{!}{
  \begin{tabular}{l|lllllllll}
    \hline 
    Compound & $T_{\mathrm{C}}$ (K) & $\theta_{\mathrm{CW}}$ (K) & $\mu_{\mathrm{eff}}$ ($\mathrm{\mu_{B}/Cr}$) & $\theta_{\mathrm{CW}}/T_{\mathrm{C}}$ & $m_{\mathrm{s,\,1.8\,K}}$ ($\mathrm{\mu_{B}}$) & $\chi_{\mathrm{HF\,1.8,\,K}}$ (\textmu\textsubscript{B}$\cdot$Cr\textsuperscript{--1}$\cdot$T\textsuperscript{--1})  & \textmu\textsubscript{B}$H_{\mathrm{c}}$ (T) \\
    \hline 
    \ce{Cs2Cr6Te7}  & 114 & 63  & 3.42 & 0.55 & 0.26 & 0.012 & 0.17\\
    \ce{Cs4Cr7Te10} & 113 & 54  & 2.26 & 0.48 & 0.16 & 0.005 & 0.36 \\
    \ce{Rb4Cr7Te10} & 128 & 149 & 2.23 & 1.16 & 0.36 & 0.009 & 0.04 \\
    \hline
  \end{tabular}
  }
\end{table}

At 1.8\,K the isothermal magnetization is hysteretic, with coercive fields of 0.17\,T (\ce{Cs2Cr6Te7}), 0.36\,T (\ce{Cs4Cr7Te10}) and 0.04\,T (\ce{Rb4Cr7Te10}) (Figure~\ref{fig:Bounce_Magnetism}(b)). Above about 2\,T the magnetization does not saturate but increases linearly up to 9\,T. Linear fits to the 6--9\,T data (Figure~\ref{fig:Bounce_Magnetism}(a)) separate a spontaneous moment $m_\mathrm{s}$ from a field-induced component with slope $\chi_\mathrm{HF}$: $m_\mathrm{s}$ = 0.26, 0.16 and 0.36\,\textmu\textsubscript{B} per Cr and $\chi_\mathrm{HF}$ = 0.012, 0.005, and 0.009\,\textmu\textsubscript{B} per Cr and T for \ce{Cs2Cr6Te7}, \ce{Cs4Cr7Te10} and \ce{Rb4Cr7Te10}, respectively.

The inverse susceptibility at 1\,T (Figure~\ref{fig:Bounce_Magnetism}(d)) becomes linear only above about 180\,K; between $T_\mathrm{C}$ and this temperature it deviates from the high-temperature line in opposite directions for the two structure types. For both Cs phases, $1/\chi$ lies below the extrapolated line and bends downward towards $T_\mathrm{C}$; for \ce{Rb4Cr7Te10} it lies above the line and flattens towards $T_\mathrm{C}$. Curie--Weiss fits between 200 and 300\,K therefore yield tangent values rather than asymptotic ones. They give $\theta_\mathrm{CW}$ = +63, +54, and +149\,K and effective moments $\mu_\mathrm{eff}$ = 3.42, 2.26 and 2.23\,\textmu\textsubscript{B} per Cr for \ce{Cs2Cr6Te7}, \ce{Cs4Cr7Te10}, and \ce{Rb4Cr7Te10} respectively. For both Cs phases $\theta_\mathrm{CW}$ lies well below $T_\mathrm{C}$, whereas for \ce{Rb4Cr7Te10} it lies above. A ferromagnet has $\theta_\mathrm{CW} \geq T_\mathrm{C}$, and the curvature of $1/\chi$ can only shift a tangent intercept upward, so that the true asymptotic $\theta_\mathrm{CW}$ of the Cs phases is lower still. A concave $1/\chi$, whose asymptote intercepts below $T_\mathrm{C}$ is the form expected for two antiferromagnetically coupled sublattices with unequal moments, i.e.\ for a ferrimagnet.\cite{blundell2001magnetism} In both cases, the sign of $\theta_\mathrm{CW}$ states only that the sum of all exchange couplings, weighted by their coordination numbers, is ferromagnetic. In mean-field theory, $\theta_\mathrm{CW} = -\frac{S(S+1)}{3k_\mathrm{B}} \sum_i z_i J_i$ for a Hamiltonian $H = \sum_{i<j} J_{ij}\,\mathbf{S}_i \cdot \mathbf{S}_j$ with $J > 0$ antiferromagnetic, where $z_i$ is the number of neighbors coupled by $J_i$; for the ruby lattice, $\sum_i z_i J_i = 2J_\mathrm{t} + 2J_\mathrm{h} + 2J_\mathrm{d} + J_{180} + \ldots$. A positive $\theta_\mathrm{CW}$ therefore requires that the ferromagnetic terms outweigh the antiferromagnetic ones in this sum. All effective moments are far below the spin-only value of 4.90\,\textmu\textsubscript{B} for high-spin \ce{Cr^{2+}}. For \ce{Cs2Cr6Te7}, $\mu_\mathrm{eff}$ = 3.42\,\textmu\textsubscript{B} corresponds to $S \approx 1.3$ and an ordered moment $gS \approx 2.5$\,\textmu\textsubscript{B}, close to the 3.60\,\textmu\textsubscript{B} found for the square-pyramidal \ce{Cr^{2+}} of \ce{K2Cr3S4}\cite{Ghazanfari_2024_K2Cr3S4} and, as shown below, to the moment obtained from DFT. 

Replacing Cs by Rb in \ce{\mathit{A}_4Cr7Te10} changes all characteristic quantities in the same direction: $T_\mathrm{C}$ rises from 113 to 128\,K, $m_\mathrm{s}$ from 0.16 to 0.36\,\textmu\textsubscript{B}, $H_\mathrm{c}$ drops by an order of magnitude, $\theta_\mathrm{CW}$ moves from below to above $T_\mathrm{C}$, and the curvature of $1/\chi$ changes sign. The smaller cation, which reduces the interlayer spacing by 0.39\,\AA\ without changing the layer geometry itself, thus shifts the system from a magnet with a visible antiferromagnetic component towards a ferromagnet. The ruby-lattice phase \ce{Cs2Cr6Te7} lies between the two in $m_\mathrm{s}$ and $H_\mathrm{c}$, but shows the largest field-induced component relative to $m_\mathrm{s}$, i.e.\ the largest antiferromagnetically coupled fraction of the three.

\subsection{Neutron powder diffraction}

\begin{figure}[h!]
    \centering
    \includegraphics[width=0.99\textwidth]{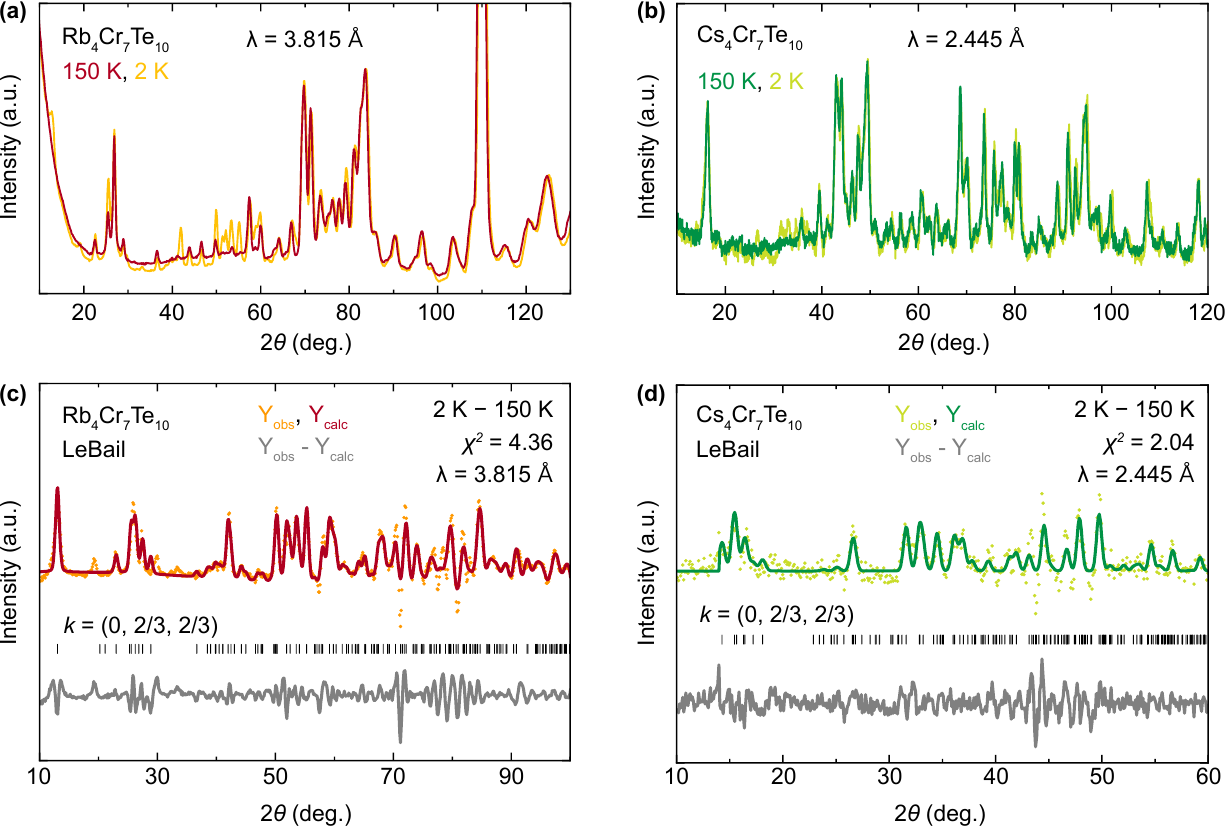}
    \caption{Neutron powder diffraction on \ce{Rb4Cr7Te10} and \ce{Cs4Cr7Te10}. (a,b) Diffraction patterns at 150\,K (dark) and 2\,K (light) of \ce{Rb4Cr7Te10} ($\lambda$ = 3.815\,\AA) and \ce{Cs4Cr7Te10} ($\lambda$ = 2.445\,\AA). Below the ordering temperatures, additional reflections appear at positions not allowed by the nuclear cell. (c,d) Le Bail fits of the difference patterns 2\,K $-$ 150\,K with the propagation vector $\mathbf{k}$ = (0, 2/3, 2/3) for \ce{Rb4Cr7Te10} ($\chi^2$ = 4.36) and \ce{Cs4Cr7Te10} ($\chi^2$ = 2.04). Observed intensities are shown as points, calculated intensities as lines, the difference in grey, and Bragg positions as ticks. The strong reflection near 110$^\circ$ in (a) stems from the Al sample container. Rietveld refinements of the 150\,K patterns are given in the SI.}
    \label{fig:neutrons_BounceP}
\end{figure}

When comparing the NPD patterns of the \ce{\textit{A}4Cr7Te10} (\textit{A} = Rb, Cs) at various temperatures, the key observation is that \ce{Rb4Cr7Te10} and \ce{Cs4Cr7Te10} develop new Bragg reflections below their ordering temperatures at positions not allowed by the nuclear cell (Figure~\ref{fig:neutrons_BounceP} (a,b)). A ferromagnet adds intensity only to existing nuclear reflections; new reflections require a magnetic structure whose periodicity differs from that of the lattice. The ordered state is therefore magnetic, and it is not ferromagnetic, which is why the spontaneous moments are small. At 150\,K, both patterns are described by the nuclear structures (SI). The \ce{Rb4Cr7Te10} sample contains about 5\,mol\,\% of the cubic oxytelluride \ce{Rb_{7.8}Cr16Te18O5} (see SI), and for \ce{Cs4Cr7Te10} a small amount of intensity remains unassigned.

For \ce{Rb4Cr7Te10}, a systematic search indexes the magnetic reflections of the difference pattern 2\,K $-$ 150\,K with a single propagation vector, $\mathbf{k}$ = (0, 2/3, 2/3), and a Le Bail fit with this vector reproduces them (Figure~\ref{fig:neutrons_BounceP}(c), SI). The vector is commensurate, with a magnetic cell of $a \times 3b \times 3c$; a component of 2/3 cannot be represented by a collinear up--down arrangement and implies a non-collinear, a spiral, or sinusoidally modulated structure in which the moments rotate or change amplitude with a period of three cells. Representation analysis yields two triclinic magnetic space groups (SI), with independent amplitudes and phases for the four Cr sites. With 21 or more parameters, these models cannot be refined against the limited number of weak magnetic reflections.

For \ce{Cs4Cr7Te10}, magnetic reflections are likewise present at 2\,K (Figure~\ref{fig:neutrons_BounceP} (b)). A systematic search returns several propagation vectors of similar quality (SI), because the shorter wavelength used for this sample leaves many reflections unresolved; the vector found for \ce{Rb4Cr7Te10}, however, indexes all of them, including the three isolated reflections below 30$^\circ$ (Figure~\ref{fig:neutrons_BounceP}(d), $\chi^2$ = 2.04). We therefore regard $\mathbf{k}$ = (0, 2/3, 2/3) as the likely propagation vector of both \ce{\mathit{A}_4Cr7Te10} phases, with the Cs case resting on compatibility rather than on uniqueness. The ground state of both compounds is thus modulated with period three; the net moment is what remains of a nearly compensated structure.

\subsection{Magnetic ground state}

All three compounds combine competing ferromagnetic and antiferromagnetic interactions with a modulated ground state carrying a small net moment: the spontaneous moments are an order of magnitude below the moment per Cr, the magnetization does not saturate up to 9\,T, $1/\chi$ of the Cs phases has the N\'eel form, and the propagation vector is different from zero. The net moment reflects incomplete compensation, to which the unequal site moments in \ce{\mathit{A}_4Cr7Te10} and the correlated \ce{Cr4Te2} vacancies in \ce{Cs2Cr6Te7} contribute.

\begin{figure}[h!]
    \centering
    \includegraphics[width=0.99\textwidth]{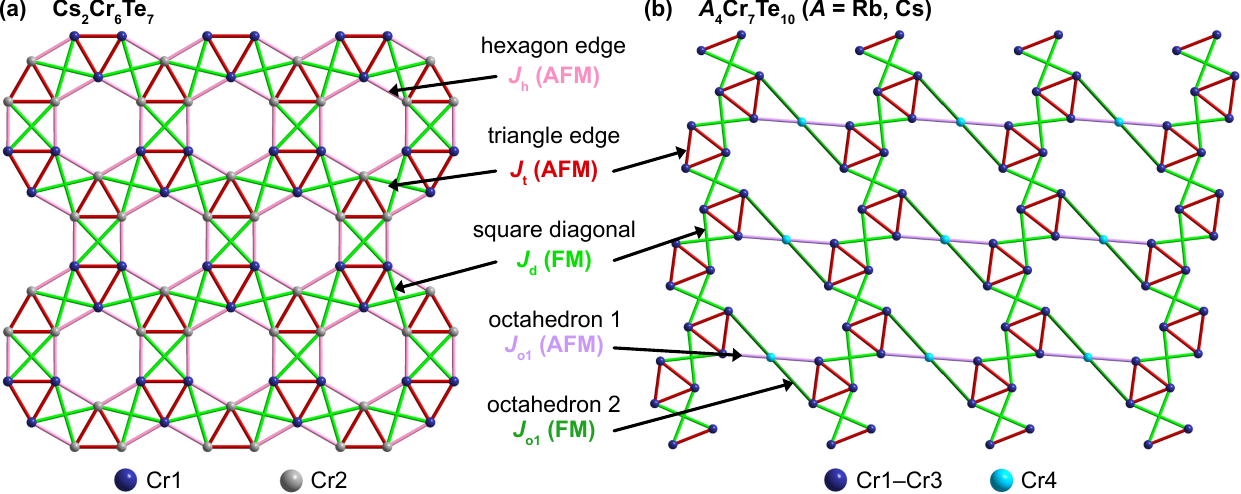}
    \caption{Cr--Cr interaction paths within the Cr lattices of (a) \ce{Cs2Cr6Te7} and (b) \ce{\mathit{A}_4Cr7Te10} ($A$ = Rb, Cs). Red/purple colors mark predominantly AFM interactions, and green colors mark FM interactions. For clarity, only exemplary hexagon para- and hexagon meta-interactions are shown.}
    \label{fig:couplings_Bounce_Struc}
\end{figure}

The competing signs can be traced to the exchange paths identified above (Table~\ref{tbl:pathsK_round}, Figure~\ref{fig:couplings_Bounce_Struc}a). DFT energy mapping, although not quantitatively converged, yields strong antiferromagnetic couplings on all three nearest-neighbor bonds of the lattice, the two triangle edges and the hexagon edge, and a ferromagnetic coupling $J_\mathrm{d}$ across the square diagonals (SI). Both signs follow the expected mechanisms: at Cr--Cr distances below 2.9\,\AA\ and Cr--Te--Cr angles of only 60$^\circ$, direct $d$--$d$ exchange dominates and is antiferromagnetic,\cite{kobayashi2016} whereas the 94$^\circ$ Te bridges of the diagonals are the Goodenough--Kanamori geometry for ferromagnetic superexchange.\cite{Goodenough1955_GKA,Goodenough1958_GKA,Anderson1950_GKA,Kanamori1957_GKA_1,Kanamori1957_GKA_2} By the same rules, the 180$^\circ$ path $J_{180}$ through the hexagon center would be antiferromagnetic. The ferromagnetic diagonals alone do not outweigh the antiferromagnetic
nearest-neighbor terms in the mean-field sum, to which further-neighbor couplings contribute as well. Because ferromagnetic and antiferromagnetic couplings of this size largely cancel, the Curie--Weiss regime is reached only at higher temperatures; the positive tangent values of $\theta_\mathrm{CW}$ should therefore not be read as the sign of the net exchange. What calculation and experiment agree on is the competition itself: strong antiferromagnetic nearest-neighbor exchange, frustrated on the triangles, against ferromagnetic coupling across the squares, with a modulated order and a small net moment as the result. In \ce{\mathit{A}_4Cr7Te10} the triangle edges and the square diagonals are retained with nearly unchanged geometry, whereas the hexagon edges and the 180$^\circ$ path are replaced by two bridges through the octahedral Cr4 site, at 3.12\,\AA\ and 70$^\circ$ and at 4.05\,\AA\ and 96$^\circ$ (Figure~\ref{fig:couplings_Bounce_Struc}b, Tables~S7 and S8).

Fixed-spin-moment DFT for \ce{Cs2Cr6Te7} gives a non-integer moment of about 2.5\,$\mu_\mathrm{B}$ per Cr, insensitive to $U$ and consistent with the value inferred from $\mu_\mathrm{eff}$. In \ce{Cs4Cr7Te10} the four Cr sites carry 2.4, 3.1, 3.0 and 4.0\,$\mu_\mathrm{B}$ (Cr1--Cr4), the largest, a localized high-spin moment, on the octahedral Cr4. The orbital fillings indicate strongly covalent Cr--Te bonding and are not informative about the formal valence; the equilibrium moment is the more robust quantity (SI).

Our results can be compared with the study of \ce{Cs4Cr7Te10} by Zhao \textit{et al}.\cite{zhao2026cs} The two data sets agree on the structure, on the magnitude of the susceptibility, which matches within a factor of two at 300\,K, and on the transition temperature, once the difference in alkali content between the samples is taken into account. The anomaly at 130\,K, which Zhao \textit{et al.} found to be insensitive to magnetic field and tentatively assigned to a density wave, is the magnetic ordering transition observed here; its small entropy is typical of a two-dimensional magnet that releases most of its spin entropy above $T_\mathrm{C}$, and the magnetic Bragg reflections exclude a non-magnetic origin. The one point on which the two studies disagree is the net moment: the single crystals show neither hysteresis nor a zero-field-cooled/field-cooled splitting, whereas our polycrystalline samples show both. Whether the net moment depends on alkali content, defect concentration, or sample history is a question for direction-dependent measurements on larger crystals.

\begin{table}[h]
\caption{Cr--Cr exchange paths within the \ce{Cr6Te7} layer of
\ce{Cs2Cr6Te7}. $z$ is the number of nearest Cr atoms along these paths per Cr atom.}
\label{tbl:pathsK_round}
\begin{tabular}{llcccc}
\hline
Exchange path & Cr pair & Bridging Te & $d_{\mathrm{Cr-Cr}}$ (\AA) & $\angle$Cr--Te--Cr (°) & $z$ \\
\hline
triangle edge, $J_\mathrm{t}$   & Cr1--Cr1 & 2$\times$Te2 & 2.754 & 61  & 2 \\
                                & Cr2--Cr2 & 2$\times$Te2 & 2.720 & 60  & 2 \\
hexagon edge, $J_\mathrm{h}$    & Cr1--Cr2 & Te1          & 2.878 & 60  & 2 \\
                                & Cr1--Cr2 & 2$\times$Te2 & 2.878 & 64  & 2 \\
square diagonal, $J_\mathrm{d}$ & Cr1--Cr2 & 2$\times$Te2 & 3.972 & 94  & 2 \\
hexagon meta                    & Cr1--Cr1 & Te1          & 4.969 & 120 & 2 \\
                                & Cr2--Cr2 & Te1          & 5.002 & 120 & 2 \\
hexagon para, $J_{180}$         & Cr1--Cr2 & Te1          & 5.757 & 180 & 1 \\
\hline
\end{tabular}
\end{table}

\newpage
\section{Conclusion}

\ce{Cs2Cr6Te7} is a crystalline realization of the (3.4.6.4) ruby lattice, the rarest of the Archimedean lattices in materials so far, and the first in a chalcogenide and with \ce{Cr^{2+}}. Together with the structurally related \ce{\mathit{A}_4Cr7Te10} ($A$ = Rb, Cs), in which the same lattice is fragmented by octahedrally coordinated Cr bridges, it extends the family of layered alkali chromium tellurides by a new building principle. In these phases, the layer-defining motif is not the \ce{CrTe6} octahedron of previously reported $A$--Cr--Te phases but the \ce{CrTe5} square pyramid. This is the telluride counterpart of the square-pyramidal \ce{Cr^{2+}} coordination of \ce{K2Cr3S4} and a fingerprint of the Jahn--Teller-active $d^4$ configuration. In \ce{Cs2Cr6Te7}, face-sharing \ce{CrTe5} pyramids form an intact ruby lattice with nearly uniform Cr--Cr distances of 2.72--2.88\,\AA; the two structure types are related by insertion of one Cr per six ruby-lattice sites.

All three phases order magnetically at $T_\mathrm{C}$ = 114, 113 and 128\,K for \ce{Cs2Cr6Te7}, \ce{Cs4Cr7Te10} and \ce{Rb4Cr7Te10}, with spontaneous moments of only 0.16--0.36\,\textmu\textsubscript{B} per Cr. Neutron powder diffraction shows that these small moments are not those of a ferromagnet: below $T_\mathrm{C}$, new Bragg reflections appear at positions not allowed by the nuclear cell, and for \ce{Rb4Cr7Te10} they are indexed by a commensurate propagation vector $\mathbf{k}$ = (0, 2/3, 2/3), i.e.\ a spiral or amplitude-modulated structure of period three. In a modulated structure, the moments largely cancel. In \ce{\mathit{A}_4Cr7Te10} the four Cr sites carry different moments; in \ce{Cs2Cr6Te7} the correlated \ce{Cr4Te2} vacancies remove spins from an otherwise balanced lattice. Both the Weiss temperatures, which fall below $T_\mathrm{C}$ for the Cs phases, and the non-integer moment of about 2.5\,\textmu\textsubscript{B} per Cr obtained consistently from Curie--Weiss analysis and DFT point to competing interactions. The nearest-neighbor bonds are 60$^\circ$ paths dominated by antiferromagnetic direct exchange; its square diagonals are 94$^\circ$ superexchange paths and ferromagnetic, and the central Te atom of each hexagon provides an antiferromagnetic 180$^\circ$ path between opposite Cr atoms, a path that only the intact ruby lattice possesses.

\ce{Cs2Cr6Te7} is the first chalcogenide and the first \ce{Cr^{2+}} realization of the ruby lattice, obtained by a change in chemistry: a lower chalcogenide content forces chromium out of octahedral coordination. With its two bond classes, its additional exchange paths through the hexagons, and a fragmented
relative that shares its chemistry but not its lattice, \ce{Cs2Cr6Te7} offers a model system in which magnetism on a ruby lattice can be studied in detail.

\section*{Author Contributions} 
F.v.R. designed the experiment. K.R. synthesized the samples. K.R., F.E., S.M., and V.P. performed the experiments. H.J. performed the DFT calculations. All authors contributed to the analysis of the data. K.R. and F.v.R. wrote the manuscript with input from all authors.

\begin{acknowledgement}
Part of this work was performed at the Swiss Spallation Neutron Source (SINQ), Paul Scherrer Institut (PSI), Villigen, Switzerland. The authors would like to thank Pascal Schouwink and Céline Besnard for their help with diffraction experiments.

\end{acknowledgement}

\begin{suppinfo}
Temperature program of the syntheses and PXRD pattern of the single-step product; SEM images, EDS compositions and elemental maps; OD analysis and stacking-disorder model of \ce{Cs2Cr6Te7} with reconstructed reciprocal-lattice planes; Rietveld refinements of the PXRD data; zero-field-cooled and field-cooled magnetization and additional isothermal and temperature-dependent magnetization data; crystal structure, crystallographic data and synthesis attempts for the side phase \ce{Rb_{7.8}Cr16Te18O5}; neutron powder diffraction at 150\,K, results of the propagation-vector search and magnetic space groups; Cr--Cr exchange paths in \ce{\mathit{A}_4Cr7Te10}; DFT band structures, densities of states and fixed-spin-moment calculations (PDF).

\subsection*{Accession Codes}
CCDC 2601798--2601801 contain the supplementary crystallographic data for this paper (\ce{Rb4Cr7Te10}, \ce{Cs2Cr6Te7}, \ce{Cs4Cr7Te10} and \ce{Rb_{7.8}Cr16Te18O5}, respectively).
\end{suppinfo}

\newpage
\bibliography{acs-achemso.bib}

\end{document}